# Emotive Room

## A BCI Interactive Architectural Interface

**Shuo Feng**
Cornell University
**Saleh Kalantari**
Cornell University
**Jenny Sabin**
Cornell University

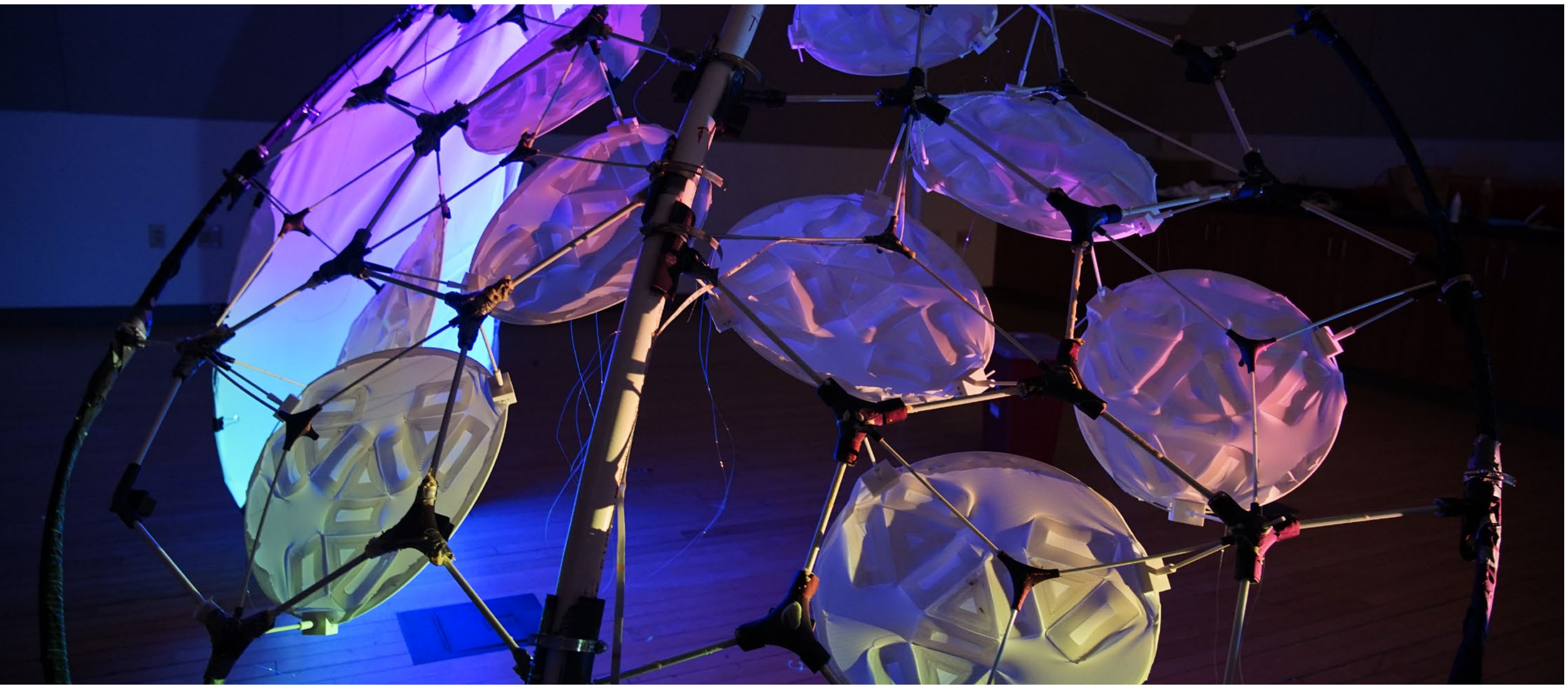

1

1 Images from the Emotive Room project (front part).

## ABSTRACT

The features of the built environment can affect many aspects of human health and well-being, including emotional and mental health. This paper presents a novel approach to applying emerging, interactive technologies in the design of interior surfaces with the goal of assisting building users in the modulation of their emotional states. Using a biofeedback approach based on real-time neurological data—in other words, a brain-computer interface—the Emotive Room project responds to users' stress levels with changes in the color and form of the interior environment. These changes are designed to help promote calmness when users are stressed, and to promote higher energy levels when users are calm. The paper describes the methods that were used to create the Emotive Room environment, the scientific grounding for our approach, and the accessible fabrications methods that were employed. Potential applications and future research paths related to the project are discussed.

# INTRODUCTION

In the modern world, many people spend up to 90 percent of of their time immersed in human-built environments (Environmental Protection Agency 1993). The features of these environments can have a significant impact on health, and architects have become increasingly concerned with designing for human well-being. However, research in this area has primarily focused on physical health, for example, by designing adaptive ventilation systems and improving thermal comfort (Bae 2022). The emotional well-being of building occupants is currently not a consideration in most architectural designs (Evans 2003).

This is unfortunate because emotional well-being is valuable, both as an intrinsic good and in relation to broader societal concerns. There is an established correlation between emotional well-being and levels of workplace engagement (B. Zhang et al. 2022; Stefani et al. 2011; Yang 2022). Emotions have also been found to play an essential role in medical outcomes (Bryant et al. 2005; Lamers et al. 2012), learning efficiency and stress management in schools (Daya 2022), and concentration levels while driving (X. Zhang et al. 2022).

In the current project, we made use of the exciting potential of new technologies to create an intelligent interactive environment with a focus on enhancing building occupants' emotional well-being. The system, which we called "Emotive Room," was designed as a bio-feedback mechanism that assesses human emotions, and adjusts the shape and lighting of the surrounding environment to prompt emotional regulation.

# STATE OF THE ART

A literature review was conducted to establish a framework for assessing and responding to human emotions through architecture. Relevant prior studies were categorized into three groups, as follows.

## Human–Robot Interaction

Researchers who focus on human-robot interaction have extensively studied the emotional aspects of robot design, particularly in workplace applications. A primary insight emerging from this literature is the value of lighting and color to affect human emotional responses (Stefani et al. 2011; Z. Zhang et al. 2022). Other researchers have conducted analyses on the utilization of robots' responses as a means to facilitate tactile emotional experiences (Farrall et al. 2023; Jung et al., 2021; Karpashevich et al. 2022). In the scope of our current project, we have chosen visual and tactile feedback as inputs for the interaction system, which can mediate feelings of tension

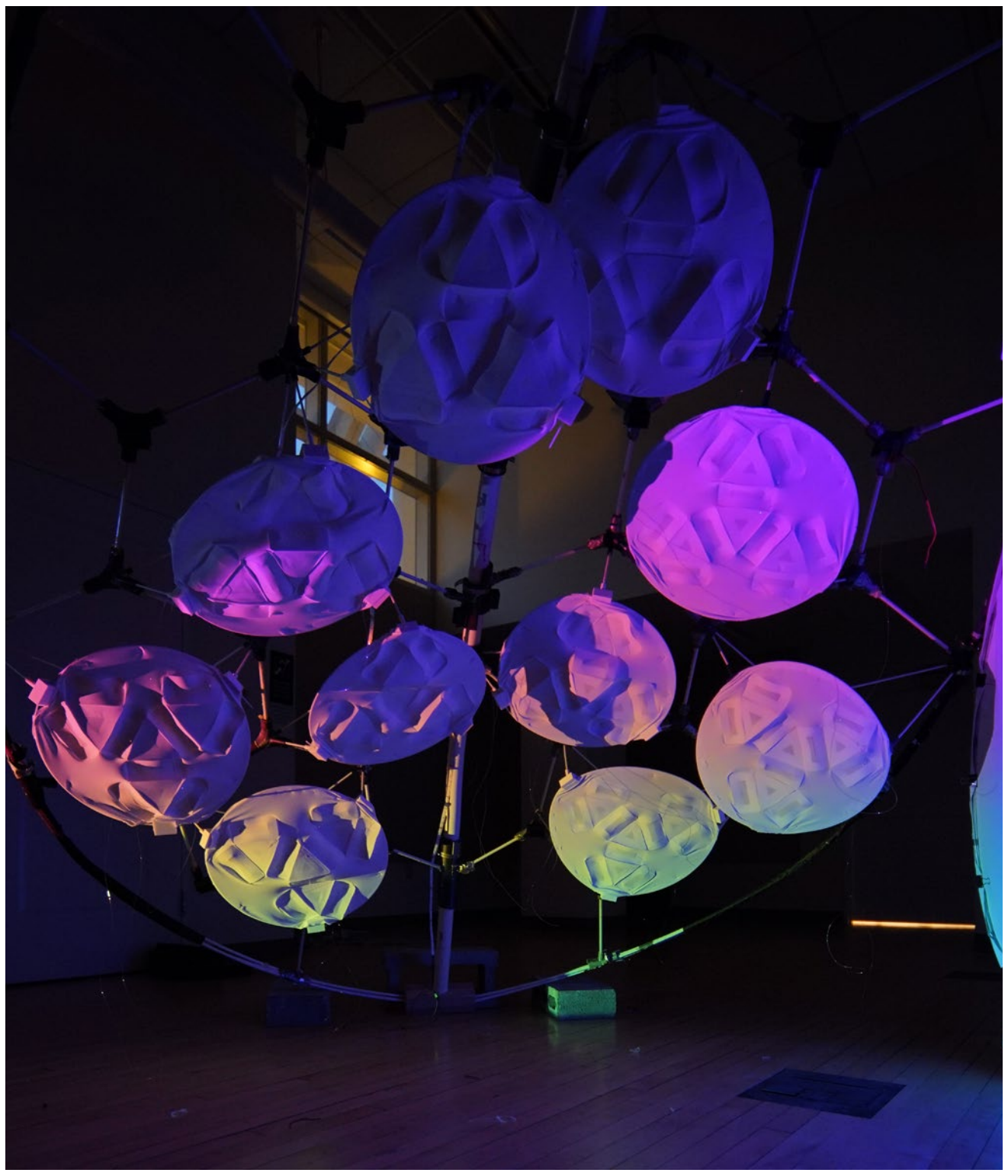

2a

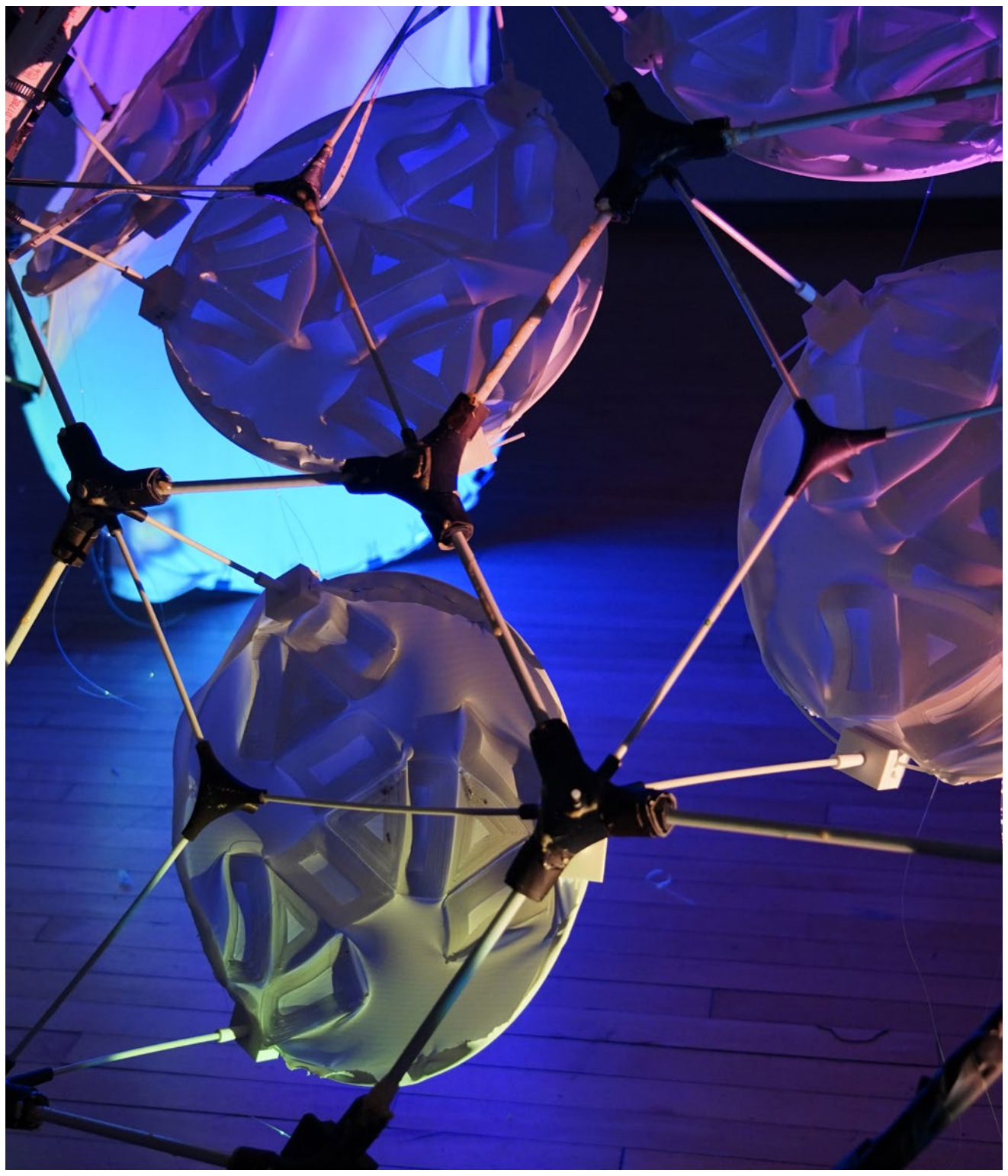

2b

2 Images from the Emotive Room project. (2a) interior, (2b) detail, (2c) single panel, and (2d) the entire frame.

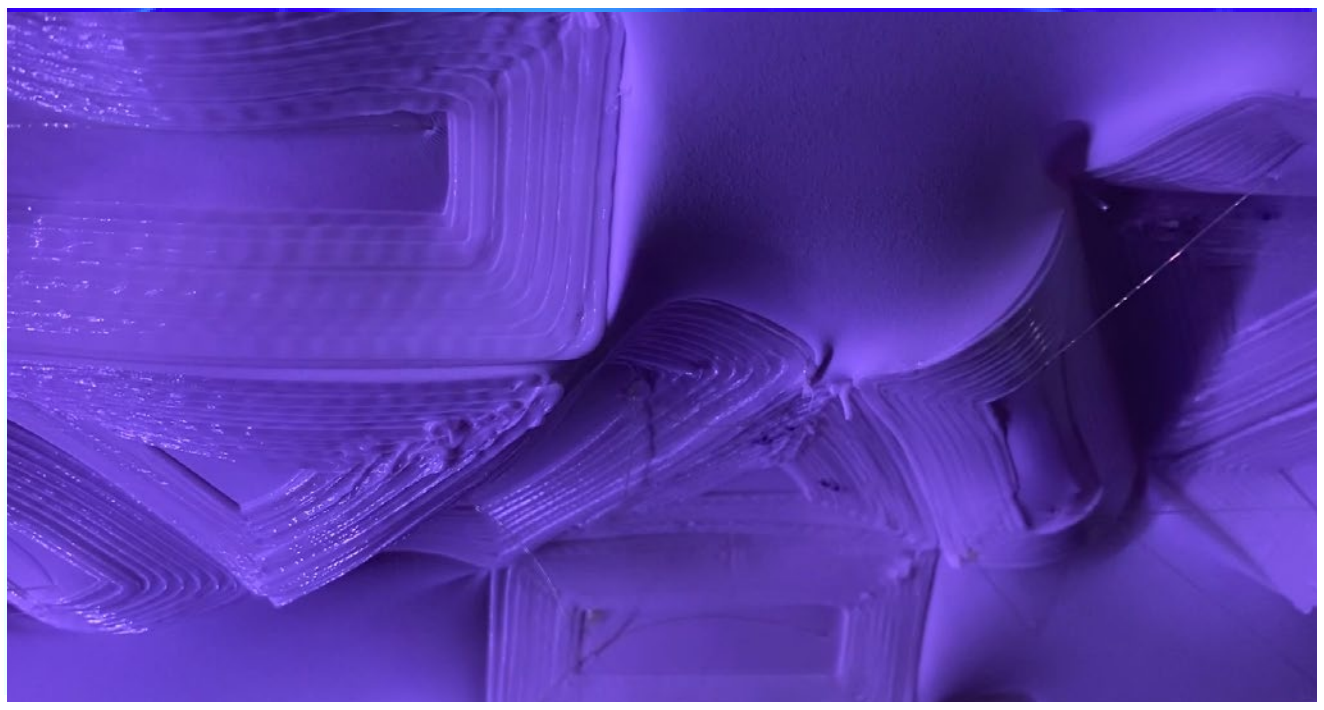

2c

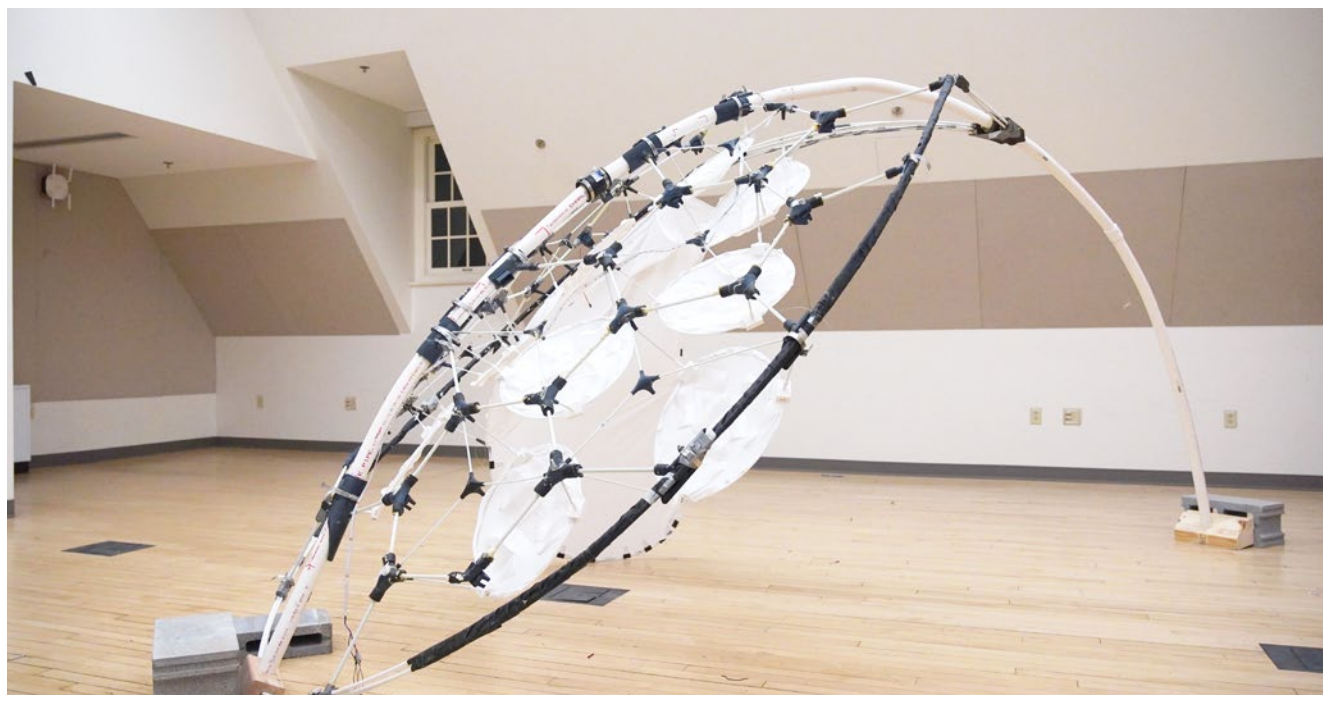

2d

through shape-changing, color-changing, and/or texture-changing functionalities. Such interactions can effectively promote positive emotional interactions between individuals and their environment. In analyzing such human emotions, researchers in this area have developed ways of interpreting subtle physiological signals, such as vocal intonation and facial expressions. However, these sensing mechanisms become ineffective in situations where it is not possible to capture the required voice or facial information (Saxena et al. 2020).

### Biofeedback Systems

Biofeedback uses the display of physiological information, such as heart rate, body temperature, and muscle tension to help people recognize and modulate these states (Schneeberger et al. 2020; Mandryk et al. 2013). Researchers have found that biofeedback is effective at improving self-awareness and modulation of emotional conditions (Choi et al. 2021; Snyder et al. 2015), and also that it can enhance the user experience of immersive environments (Weibel et al. 2023; Dey et al. 2018).

Most visual biofeedback systems present their output using two-dimensional representations, which can diminish their effectiveness for certain conditions (Yu 2016; Mandryk et al. 2012). Other researchers have explored alternative forms of biofeedback, such as ambient light displays (Yu et al. 2018), music (Hildt 2021), and tactile feedback (Choi et al. 2021). Based on prior studies, it is evident that a novel approach emerges by combining biofeedback with interactive mechanisms and tangible mediums. This approach has the potential to promote self-regulation and guide users to achieve positive emotional states by influencing their breathing frequency. In our project, we aim to transform biodata into environmental representations, manifesting them through intelligent environmental expression. This approach not only enhances users' self-awareness, but also enables the design of beneficial, affective interactions based on emotion recognition signals. In terms of selecting the breathing frequency, a literature review suggests that lower heart rate variability (HRV) amplitudes occur at breathing frequencies ranging from 2.4 cycles/minute to 9 cycles/minute, while the highest amplitudes of HRV are observed at 6 cycles/minute (Schnädelbach et al. 2012). Heart rate variability refers to slight fluctuations refers to slight fluctuations in the time intervals between heartbeats, and has predictive implications for emotion regulation abilities (Appelhans and Luecken, 2006; Williams et al. 2015). Individuals with higher HRV demonstrate better emotional control and perception. Therefore, in our experiment, we leaned towards choosing a lower breathing frequency to guide users in regulating their emotions.

### Smart Materials

Innovative, shape-changing materials have previously been used in the design of toys and other objects used to promote emotional regulation. These materials include computational textiles (Seo and Aravindan 2015), soft-actuators (Sabinson et al. 2021), and shape-memory polymers (Kim et al. 2021). For the current project, we selected computational textiles, which contain embedded sensors and actuation mechanisms that enable responsive shape-changing, color-changing, and/or texture-changing functions. Such materials can be effectively used to facilitate feedback mechanisms from humans to the environment, and back again (Jiang et al. 2020; Davis 2017).

### Interactive Architecture

Interactive architecture, as a new direction in the field of architecture, has primarily focused on physical health and passive interactions. Examples include designing adaptive ventilation systems and improving thermal comfort (Bae 2022). However, the emotional well-being of building occupants is often overlooked in most architectural designs (Evans 2003). In our search using keywords, such as "affective computing," "interactive architecture," and "smart environment," we found a limited number of articles related to emotional interactive architecture (Davis 2017; Schnädelbach et al. 2012; Farahi, 2019). Some of these articles lack specific interactive contexts and input

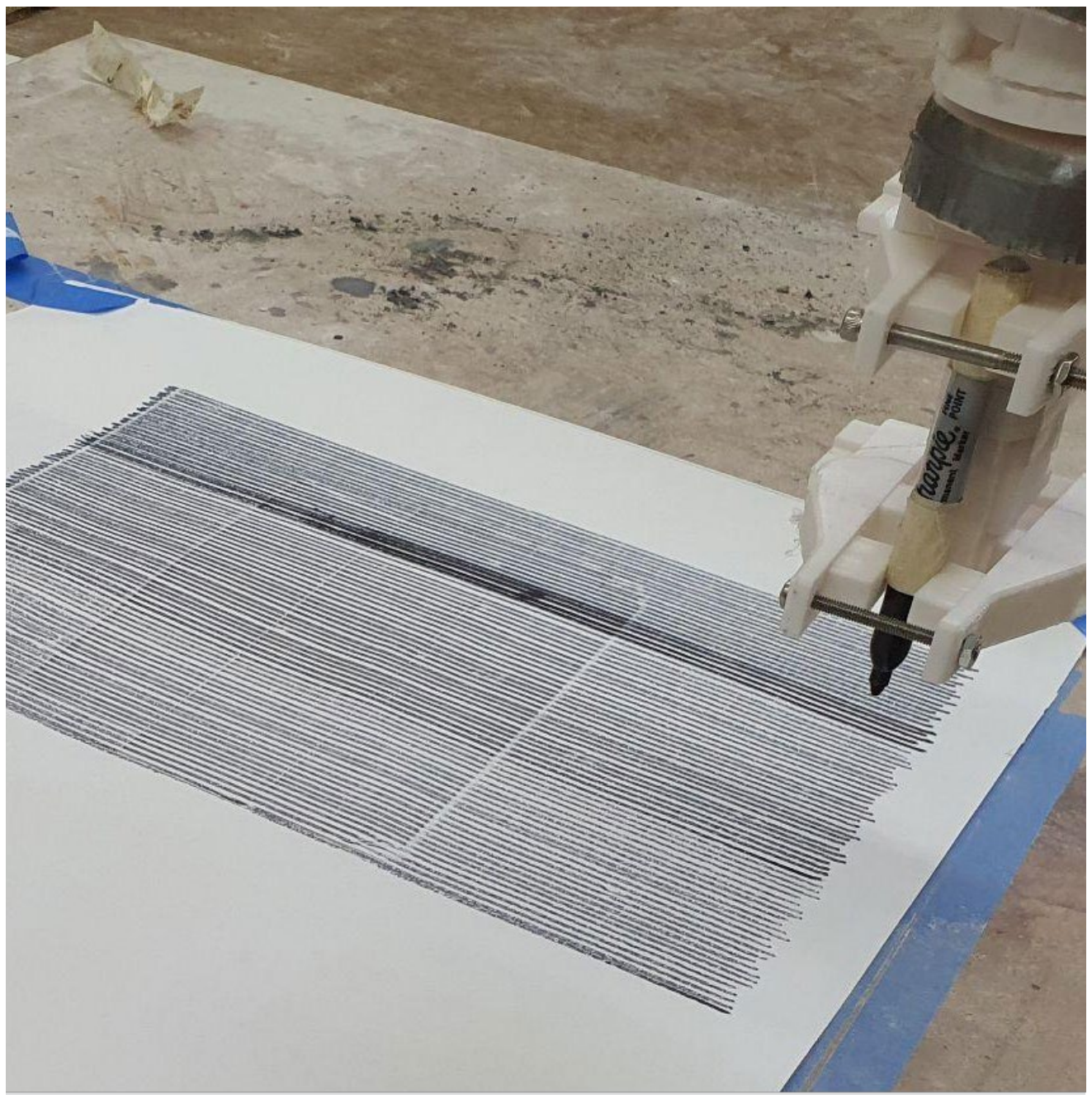

3a

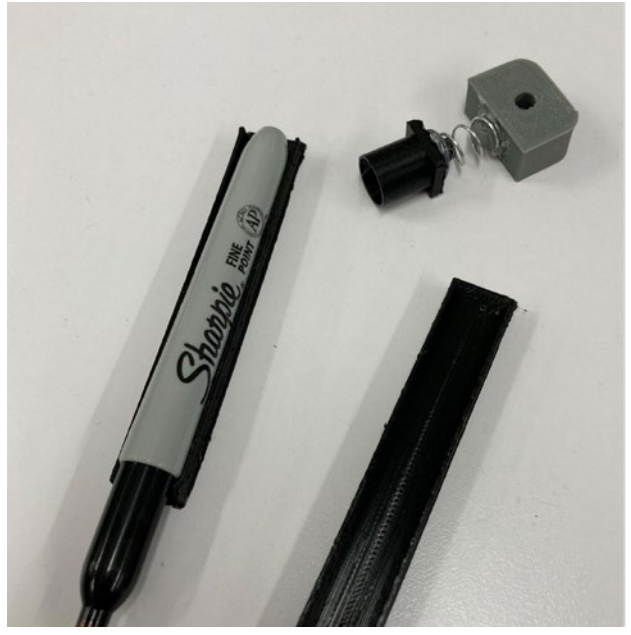

3b

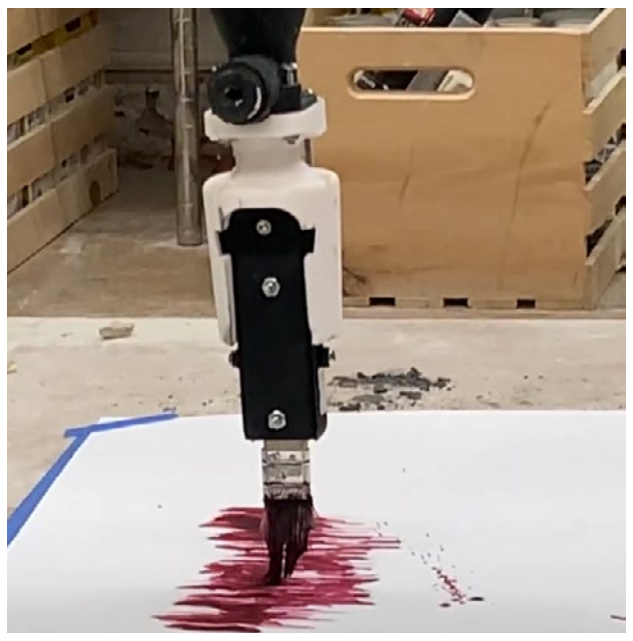

3c

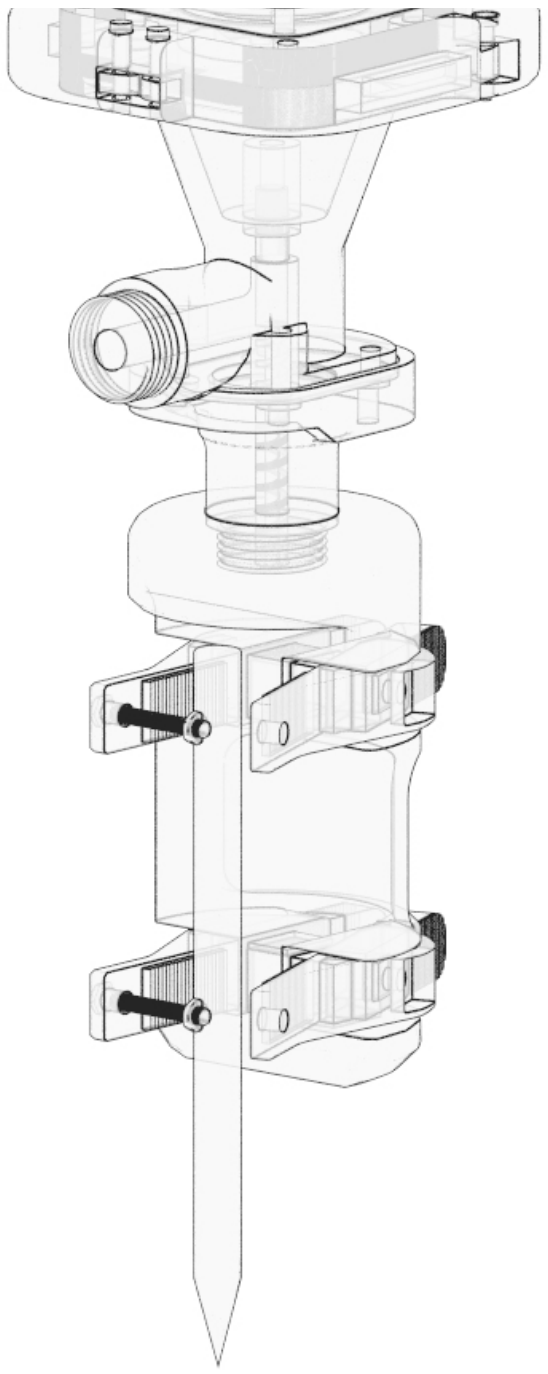

3d

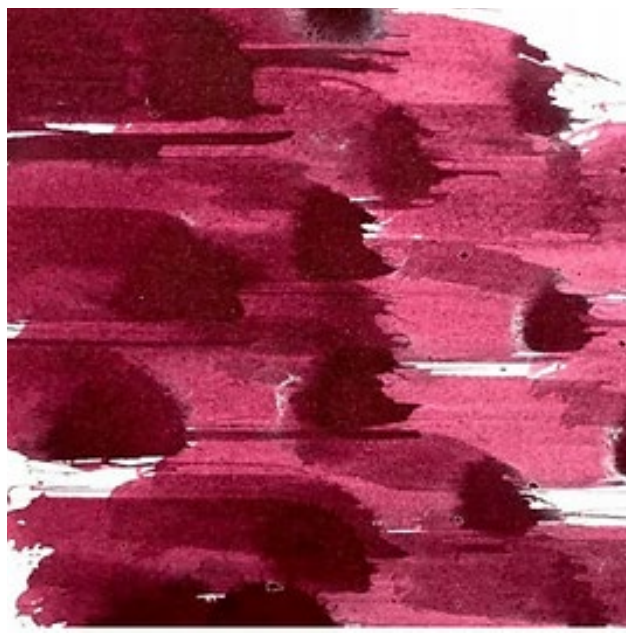

3e

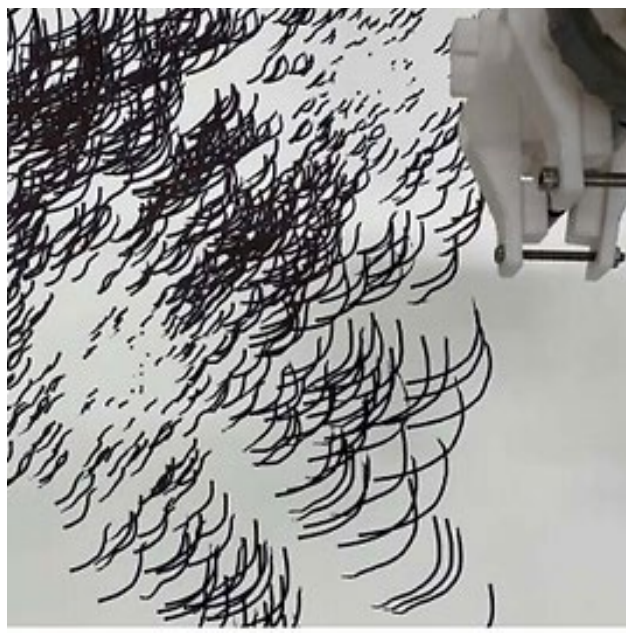

3f

3 Research on end-effector and robot arm drawing: A Group Project by JSLab. 3a, 3e, and 3f, respectively, show the painting effect of combining end-effector with an oil pen, watercolor and other pens. 3b, 3c, and 3d show the structure of the end-effector and how it is connected to the robotic arm.

information, resembling preliminary work-in-progress research without experimental validation. Additionally, some studies lack a focus on the investigation of architectural materials themselves. This study aims to fill these research gaps and explore the possibilities of emotional interactive architecture.

## METHODS

The goal of the Emotive Room project was to create a technology-embedded, multi-sensory architecture that would enable physiological monitoring and dynamic building adaptation for the purpose of promoting positive human emotions. The project used advanced textile design, sensing technology, and biofeedback systems to accomplish this purpose (Figure 1and2).

We divided the work into three phrases. Phase 1 included the literature review, the design and fabrication of interactive surfaces, and the creation of a biofeedback system. In Phase 2, we conducted a user study to verify the feedback’s effectiveness in modulating emotional states. In Phase 3, we focused on refining the design based on the user study. The current paper reports on Phase 1 of the project, presenting Emotive Room’s design considerations and outcomes.

Fortunately, we had a readily accessible and highly relevant user group available to our fellow architecture students. Such students face extremely demanding schedules and high workloads, often resulting in negative emotional states and reduced work effectiveness (Bachman and Bachman 2006). This allowed for an effective convenience sample to evaluate the impact of Emotive Room on emotional regulation in a working environment. We were able to recruit architectural students in the studio who were working on other, unrelated projects to assist us in testing the impact of Emotive Room.

### Structure and Material Research

Our structural design goals encompassed the following aspects: (a) we wanted the system to incorporate a modular design to facilitate production and adaptability to various

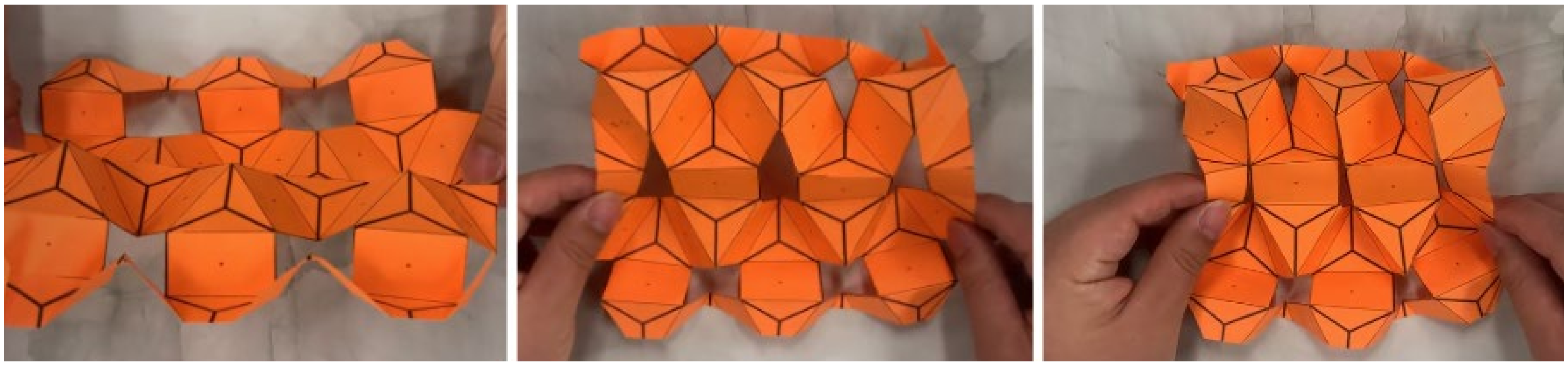

4

environments; (b) we sought to employ a user-centric design approach, focused specifically on the needs of architectural students in a studio setting; and (c) we emphasized the use of strong materials to facilitate scalability without requiring significant structural modifications.

When approaching this challenge, we reviewed suitable actuators and structures commonly used in interactive and adaptive interfaces. These fell into two main categories. The first was soft robots, which often use inflatable structures; and the second was tendon-driven systems, which use folding patterns to achieve structural changes. We undertook extensive research on these two fundamental types of structures and ultimately decided to use the tendon-driven approach, as described below in the 'Results and Discussion' section of this paper. While soft robots may also be an effective approach to adaptable surfaces, we were intrigued by the novel possibilities of the lesser-used tendon system, and felt that its aesthetic would be highly suitable for an architectural workspace. Additionally, it is worth noting that the use of soft robots often involves noisy air pumps, which could result in an unpleasant user experience. Considering that our project focused on pressure regulation, the adoption of soft robots could lead to certain unfavorable outcomes.

Origami/kirigami, tendon-driven systems offer notable advantages. Firstly, they exhibit structural adaptability by utilizing folding patterns to achieve versatile and precise structural adjustments. This adaptability enables them to accommodate various tasks and environments effectively. Additionally, these designs are scalable, allowing for customization to meet specific size requirements, making them applicable to a wide range of applications and spatial constraints. Lastly, the pre-defined folding strategies facilitate easy driving of the system, enhancing its efficiency in folding operations.

### Large-Scale Fabrication

Most commercially available 3D printers are limited to a size of 30 cm x 30 cm, which did not meet our project's scale requirements. Luckily, our laboratory had an ABB robot arm (IRB 4600) that we transformed into a large-scale 3D printer by attaching a suitable end-effector. However, the market price of such an end-effector exceeded our project budget. As a result, we undertook the task of developing our own do-it-yourself (DIY) version, including the necessary operating software. The outcomes of this process are discussed in the 'Results and Discussion' section of this paper. .

Simultaneously, the pursuit of designing an end-effector that combines 3D printing functionality, aesthetic appeal, and improved adaptability has become an intriguing area of interest. Expanding on previous research conducted in our lab, we conducted a series of user studies involving various end-effectors for robot arms, such as brushes, markers, and other tools (see Figure 3). Additionally, we created Grasshopper (GH) code to control the robot arm, based on these end-effectors. The valuable insights gained from these studies have provided us with significant experience that will greatly contribute to future research endeavors.

### Actuators

An appropriate actuator is essential, especially for an emotion-regulation interface. Existing interactive structures mostly use either pneumatic devices or rigid mechanical motor connections. The former risks causing emotional discomfort for the user because of the loud sounds that it generates. The latter, with its complex mechanical components, has the potential to cause visual and tactile displeasure. We, therefore, embarked upon an in-depth exploration of novel actuator materials that would be suitable for our goals. Furthermore, we placed significant emphasis on the strategic positioning of the actuators, recognizing its paramount importance in achieving an effective interactive system. This constituted a pivotal focus of our research.

### Biofeedback System

A crucial aspect of the Emotive Room design was its ability to register users’ emotional states. We drew primarily from

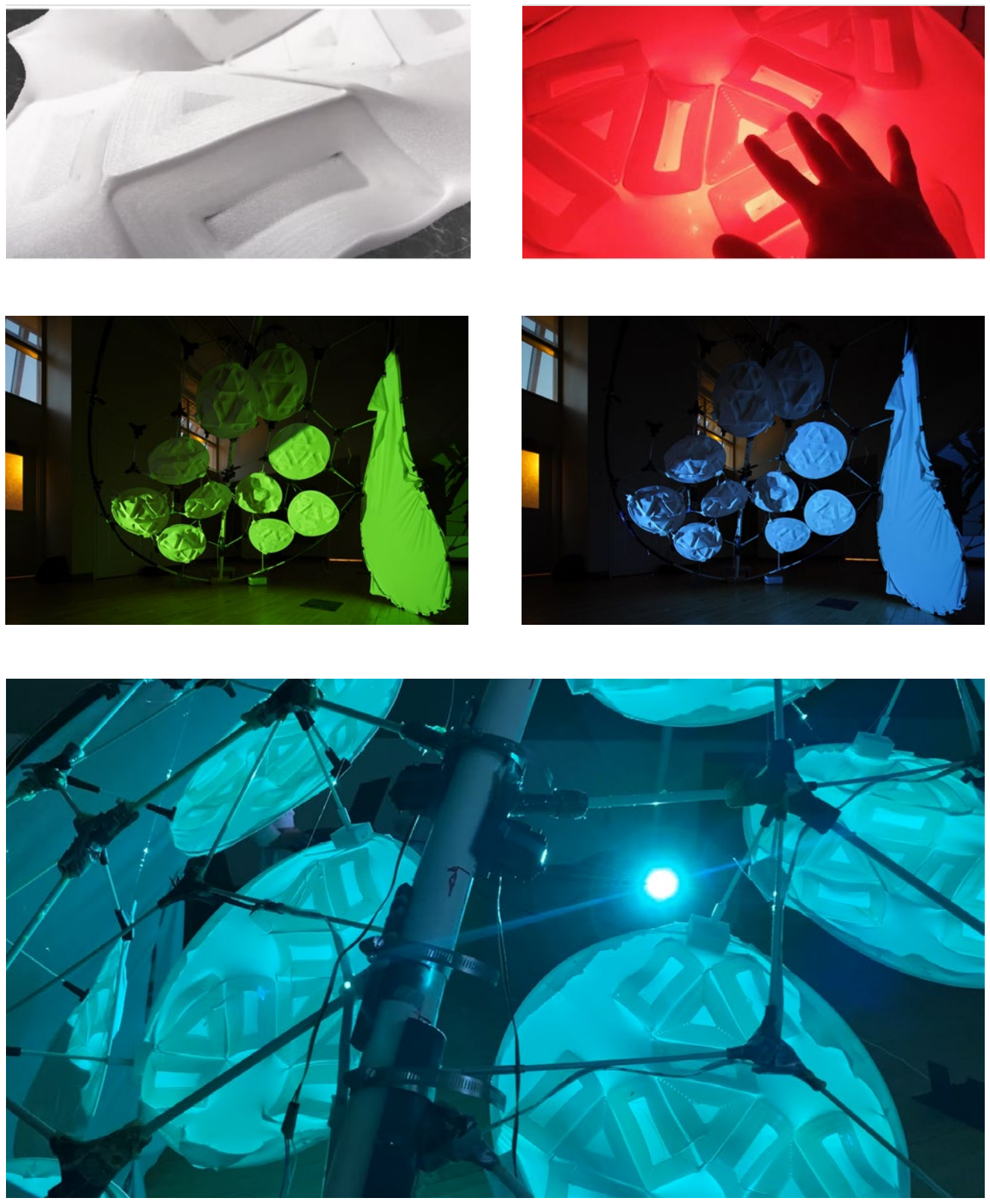

5

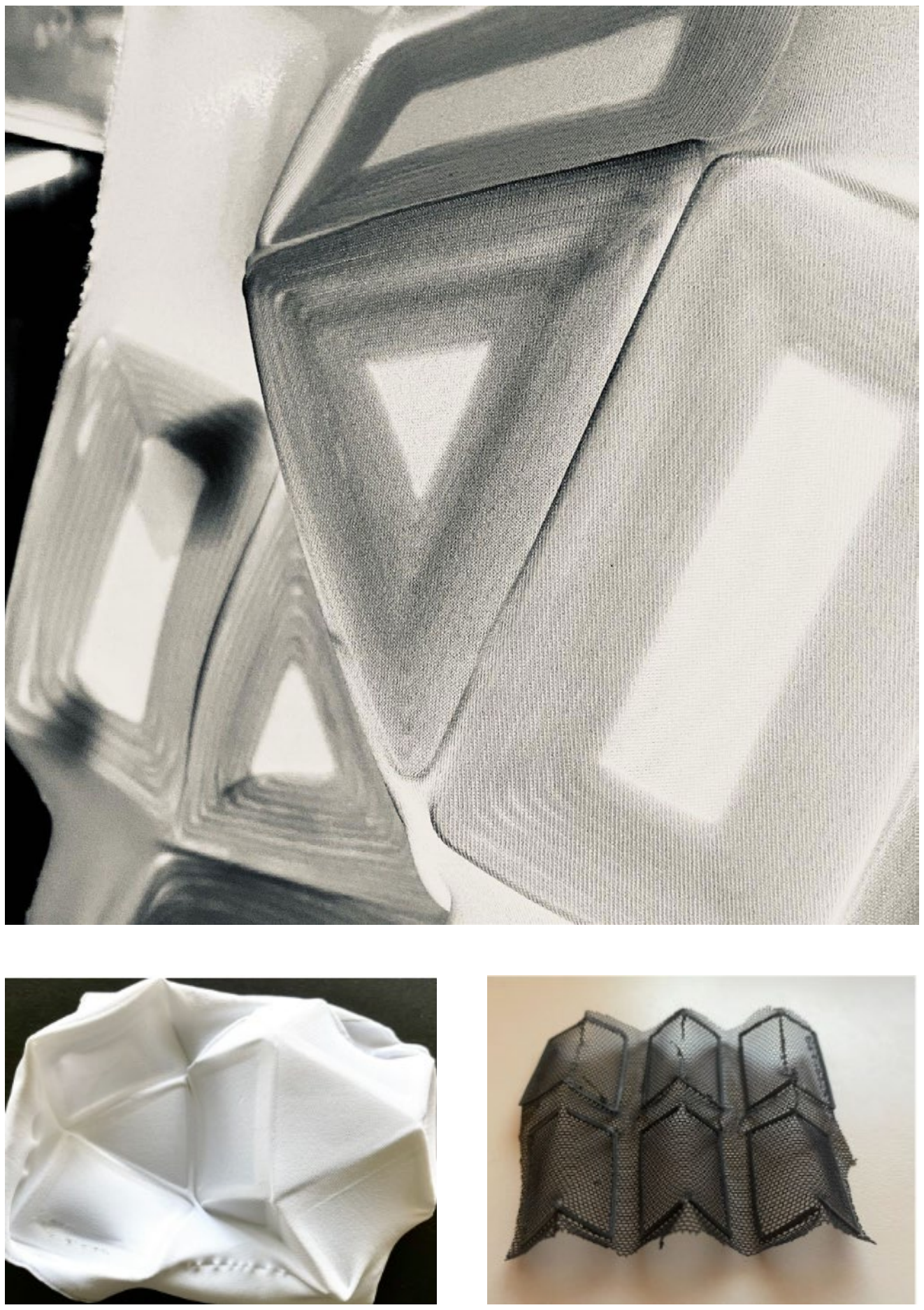

6

4 Lattice kirigami.

5 Simultaneous shape changes and light color changes.

6 Subtracting elements from the kirigami pattern, and combining it with 4D printing.

literature on biofeedback systems In this study, our main objective was to investigate the potential of biofeedback sy stems and, in particular, examined the types of sensors that have been used in prior work to deliver effective real-time feedback. The ease of secondary development for these biosensors was also crucial in our decision-making process. We decided to use an electroencephalography (EEG) system to provide the relevant input about users’ brain states. This approach requires wearing physical sensors, and it is, therefore, in some ways more burdensome for users compared to techniques such as voice analysis or facial-expression analysis. However, it is highly robust and does not require the user to frequently speak or to look toward the sensor.

Drawing on prior research on emotional regulation, and considering the involvement of architectural environments in facilitating positive emotional interactions, this study explores how elements within the built environment can serve as the main agents of interaction. We decided to focus on two feedback mechanisms. First, we used colored light, following the well-established principle that warm colors (red, orange, and yellow) tend to enhance human arousal levels and feelings of alertness and energy, while cool colors (green, blue, and indigo) tend to decrease arousal and promote feelings of calmness (Thapan et al. 2001; Kuijsters et al. 2015; Liberman 1991; Ross et al. 2013). Second, we used the frequency of shape changes in the environment as a way to affect users’ emotional states. Shape-change frequency has previously been used as an effective tool for communicating emotion (Davis 2017), as well as for adjusting users’ breathing rates which, in turn, can affect calmness and arousal (Choi et al. 2021; Schnädelbach et al. 2012).

## RESULTS AND DISCUSSION

### Material Experiments

Our research into folding structures led us to an approach called lattice kirigami (Castle et al. 2014; Sabin et al. 2016). Compared to inflatable structures or traditional origami folding, lattice kirigami uses cuts and holes in the material to produce a greater range of flexibility. It also enables a greater ease in programming the material’s behavior, and creates less noise during operation, compared to other types of adaptive materials.

| Name | Description | Picture | CAD Model |
| --- | --- | --- | --- |
| Hinge 1 | There is no filling structure in the gaps/cuts.<br>The gap width is 1, 2, 3mm respectively. | 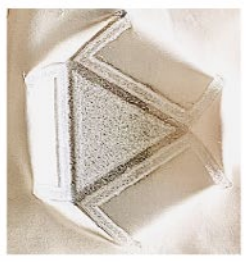 | 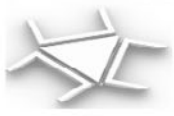 |
| Hinge 2 | The filling structure in the gaps is distributed along the direction of the gap.<br>The gap width is 1, 2, 3mm respectively. | 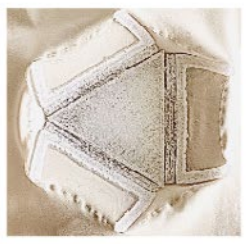 | 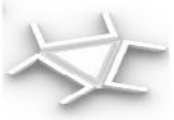 |
| Hinge 3 | The filling structure is distributed perpendicular to the direction of the gap.<br>The gap width is 1, 2, 3mm respectively. | 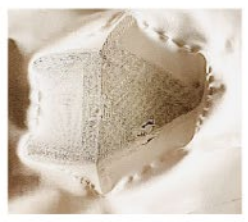 | 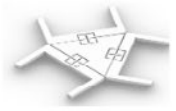 |

Table 1: Material experiments.

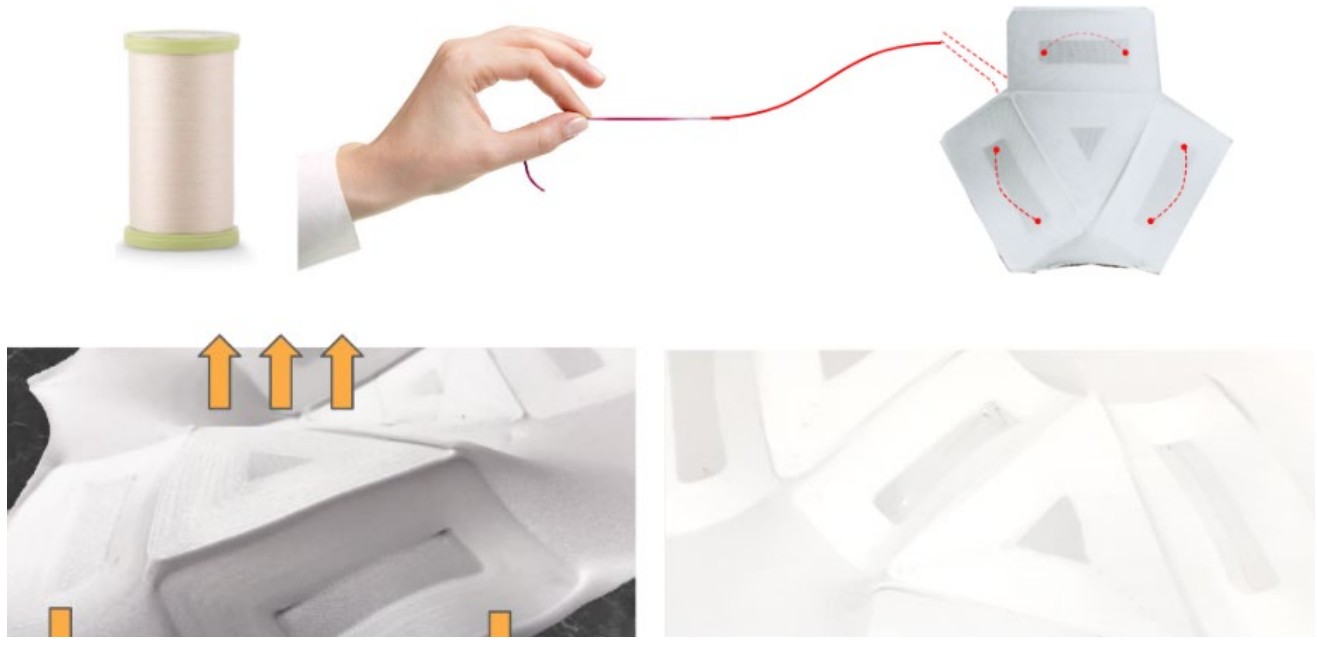

8

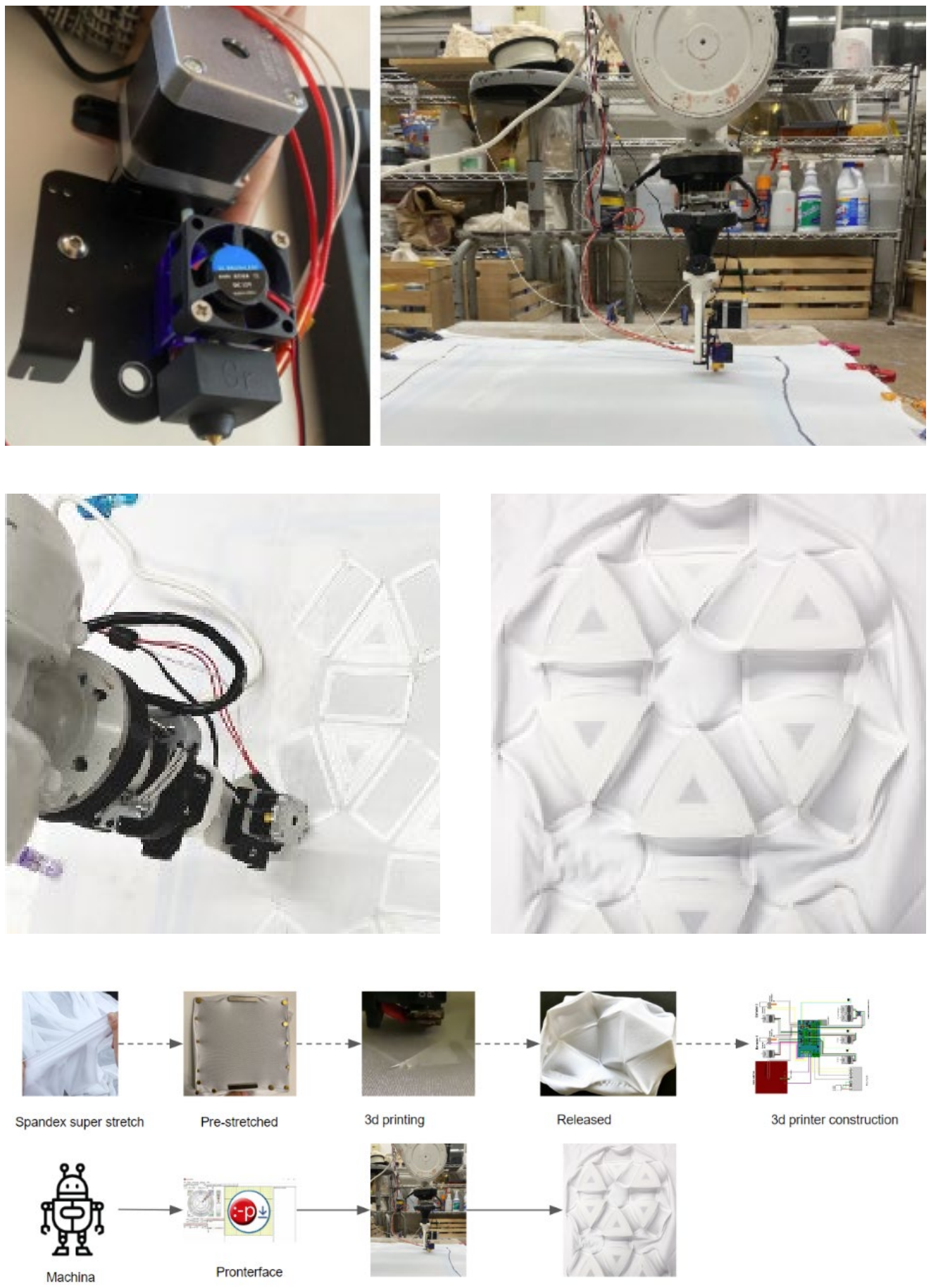

7

We compared various traditional folding patterns, considering their structural stability, and ultimately chose a complex pattern called Sixon. The isotropic folding method used in Sixon achieves a relatively unified adaptive surface (Figure 4).

Another advantage of the kirigami structure is that it can incorporate combinations of different materials. The challenge in this regard was to identify a material that could provide effective visual feedback during the shape changes, while also conveying color changes (Figure 5). We adopted an approach called “4D printing,” in which 3D-printed objects are programmed to transform autonomously over time in response to environmental stimuli, such as heat or light. Inspired by the “Active Shoes” project at MIT (https://selfassemblylab.mit.edu/active-shoes) and the hyperbolic origami project of Sebtien Callens and colleagues (Callens et al. 2019), We utilized 3D printing to apply a kirigami pattern onto a pre-stretched, spandex, superstretch fabric. The high temperature during the 3D printing process caused the material to melt and adhere to the fabric. Once the printed material solidified, the composite underwent repeated shape transformations due to the different material elasticities between the 3D printed material and the fabric (the pre-stretched fabric being significantly more elastic). The deformation of the composite material followed the folding strategy of the simplified kirigami pattern thatn was 3D printed.

We tested several different parameters to achieve the best self-folding effect, including adjustments in the living hinge structure used inside of the cuts [the living hinge structure is inspired from (Liu et al. 2018)], the cuts’ width, the printing thickness, and the printing materials (Figure 6). The most central variable in terms of affecting the folding was the filling material, for which we evaluated three options, labeled as Hinge 1, Hinge 2, and Hinge 3 (see Table 1). We found that all of these approaches had good shape-restoration abilities, but that the use of minimal filling material had the greatest foldability. We, therefore, adopted Hinge 1 (no filling structure) for the prototype design, using 1-mm-wide cuts, and employing thermoplastic polyurethane (TPU) material with a thickness of 2mm.

To construct a low-cost end-effector for printing, we needed to select a 3D printhead and extruder, a control

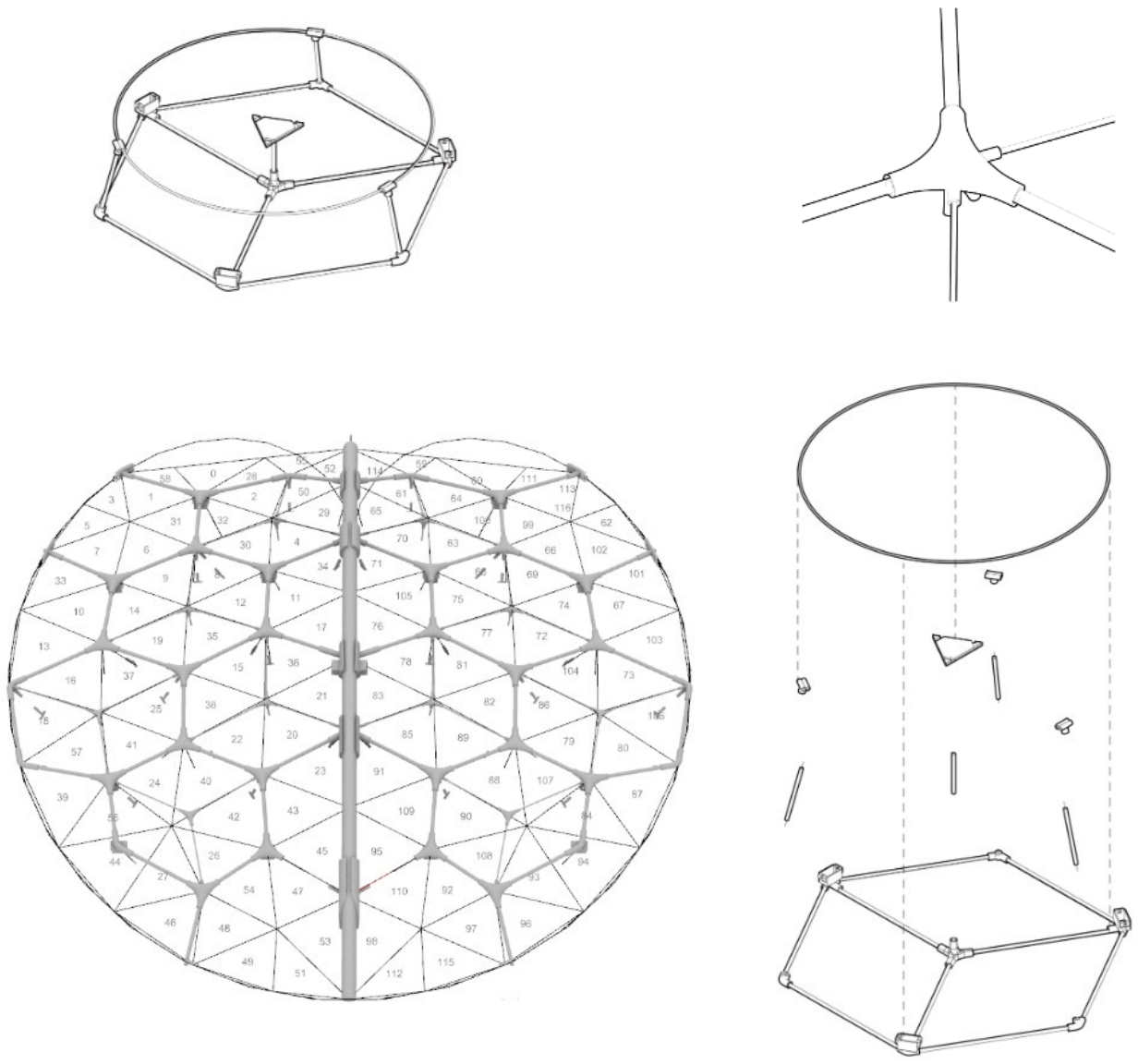

9

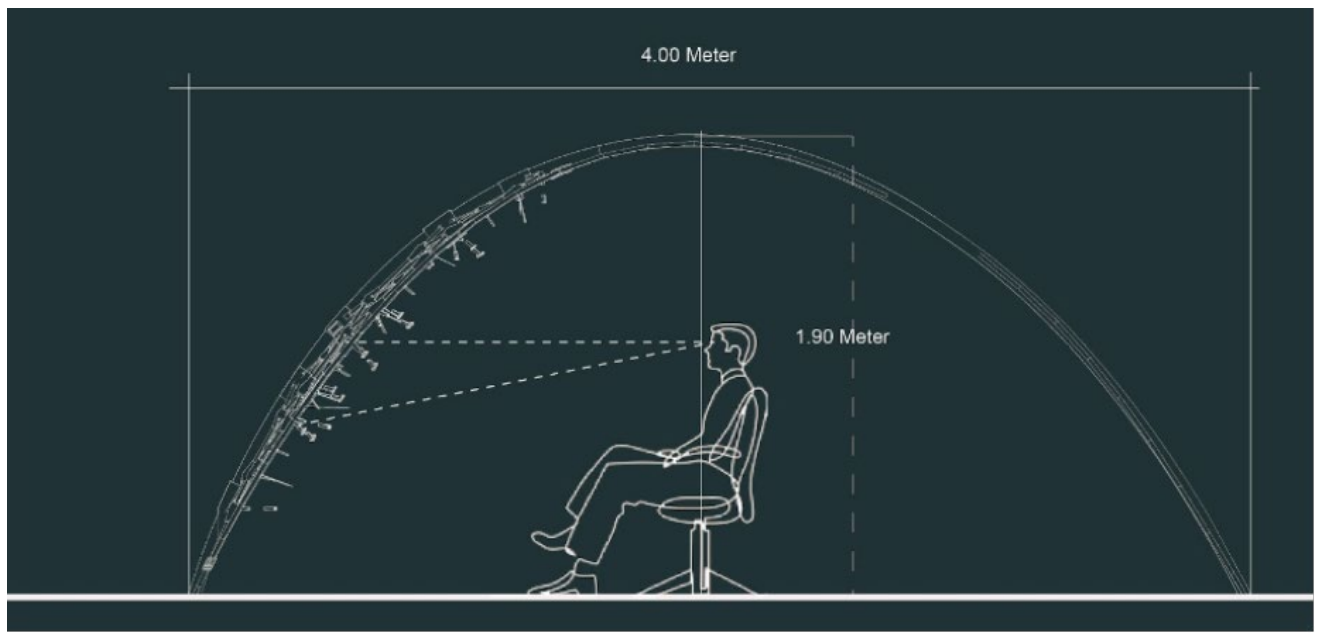

10

7 Four-dimensional print workflow.

8 Soft tendon system to effect material shape changes.

9 The curvature of graphene-based structures can be controlled by adjusting a single joint.

10 Users' field of view.

motherboard, a power supply, and relevant software. There are many options available for each component; after examining the possibilities, we selected the Sprite Extruder Pro 300 Celsius Print Head, the Ramp 1.4 motherboard, the DC 12v power supply, and Pronterface and Machina software components (Figure 7).

### Soft Tendon System

The primary goal of using a soft-tendon actuator system was to reduce noise and harshness, and thereby provide the user with a positive experience. We were inspired in this regard by previous work in textiles that focused on “soft” actuators (Millentrup et al. 2019; Albaugh et al. 2019). Quilting thread was selected as the primary material for the tendon system because it has minimal friction and is strong enough for actuating 3D print material, such as TPU(Thermoplastic Polyurethane) (Figure 8).

An additional challenge was how to integrate this tendon system with the 4D printing material. The position of each tendon was defined by the kirigami folding pattern, which consists of “valley folds” (indentations) and “mountain folds” (protrusions). For the indentations, we placed the connecting tendons on the upper side of the fabric, and for the protrusions we placed them on the underside. Each tendon was manually sewn onto the fabric.

### Form-finding and Assembly Fabrication

To achieve a modular design, we took inspiration from the part-to-whole architectural patterns of Jenny Sabin and colleagues (2020), by accumulating single similar units to form complex surface structures. The atomic structure of graphene, which consists of equilateral hexagons, served as the basis for this overarching assembly. The graphene structure, in addition to being aesthetically pleasing, lends itself to intuitive and inexpensive assembly due to its identical components, and it is easy to control the curvature of the overall surface by changing the parameters of a single joint (Figure 9). Individual units of our printed design were assembled together on a supportive frame in this fashion.

Regarding the overall structural design, our primary consideration was how to provide an immersive space for the architectural students, taking into account their

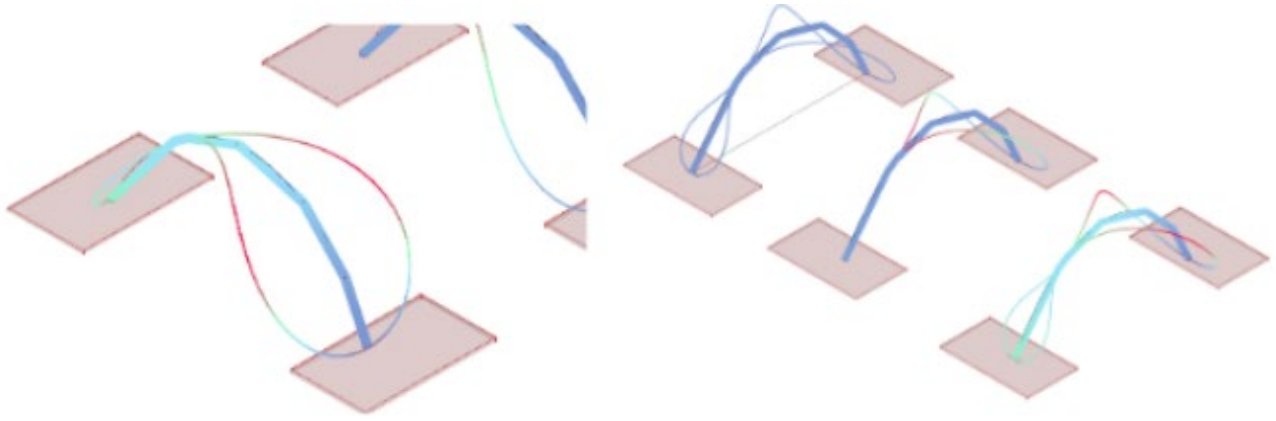

11

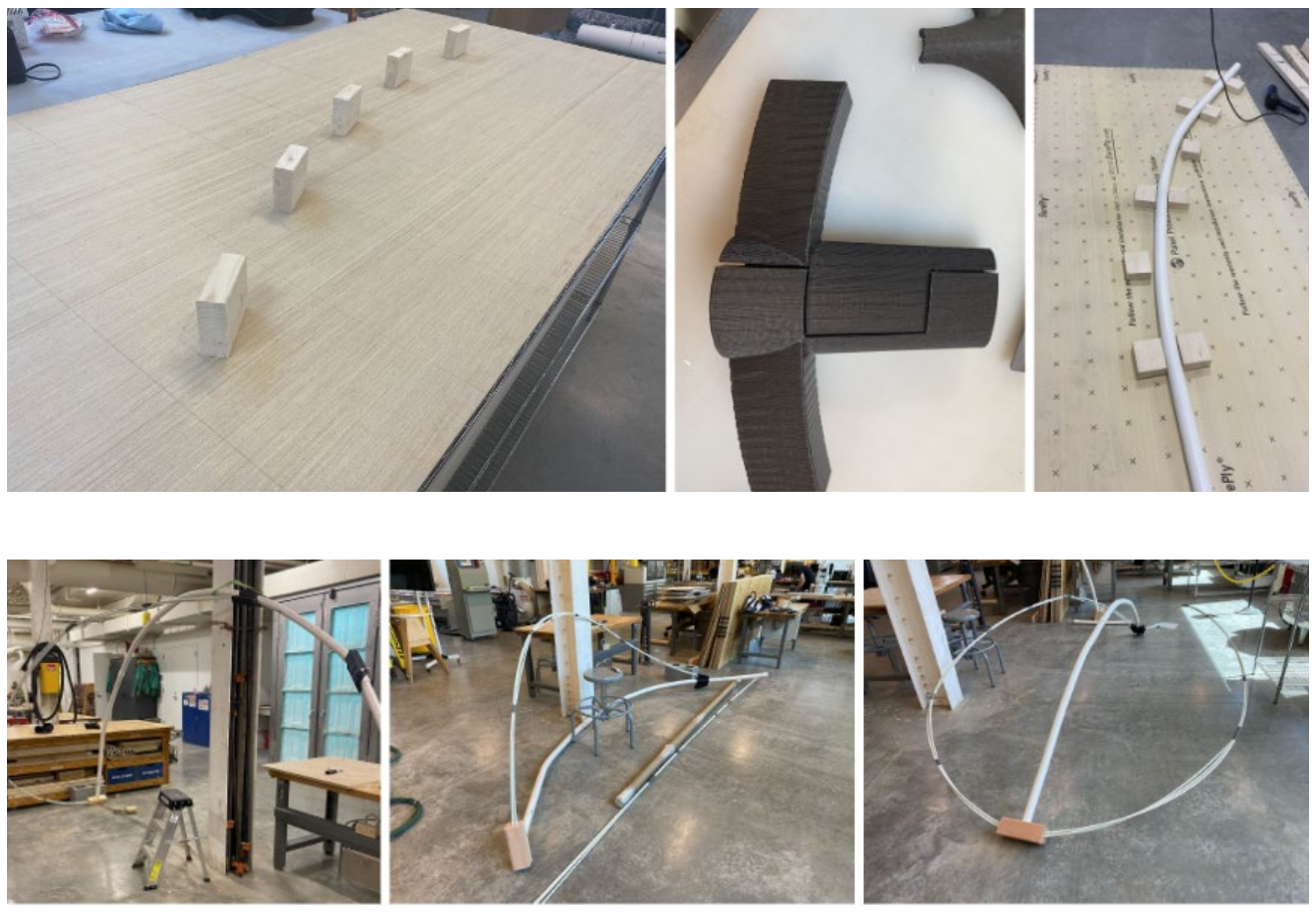

12

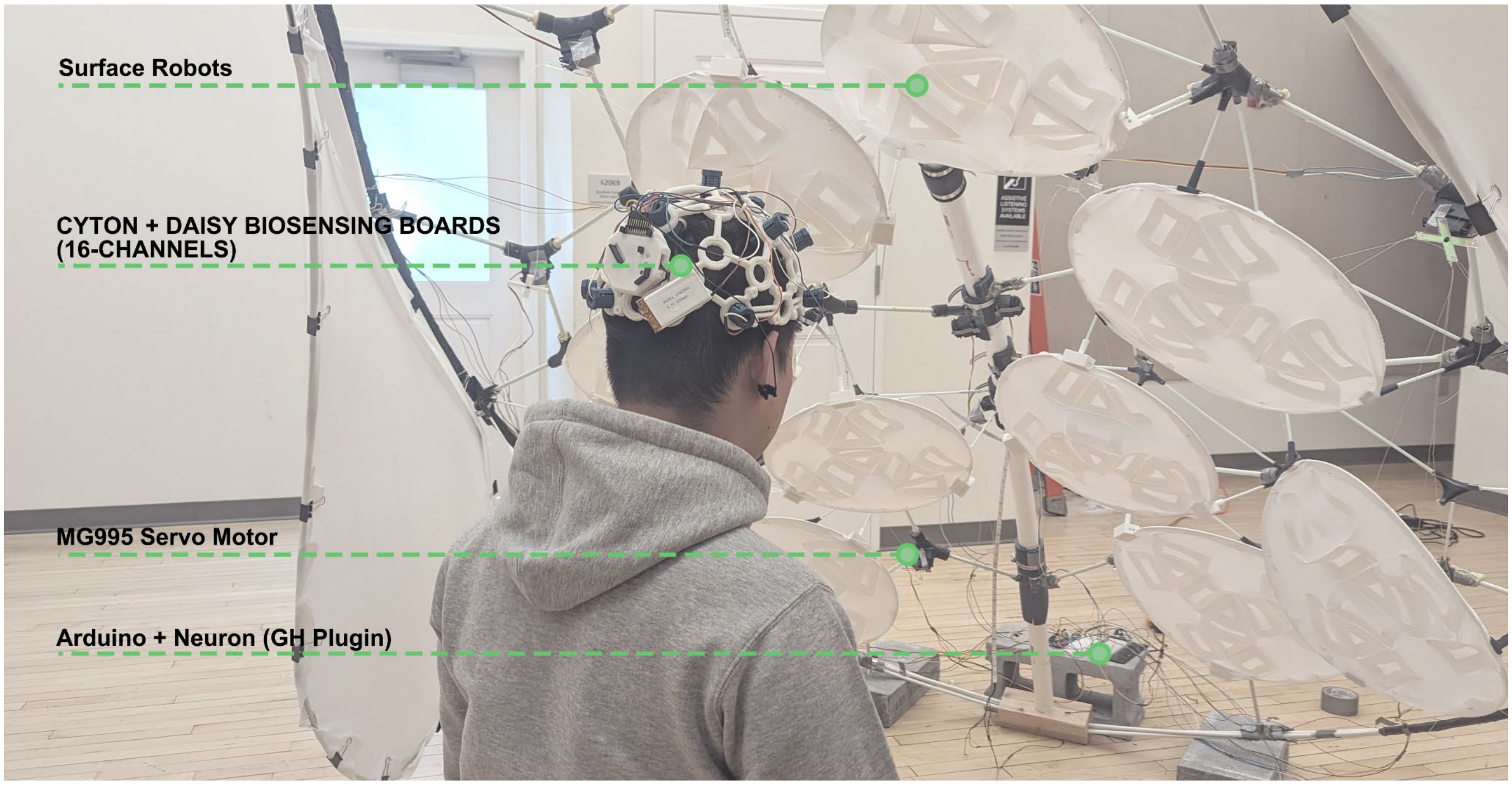

13

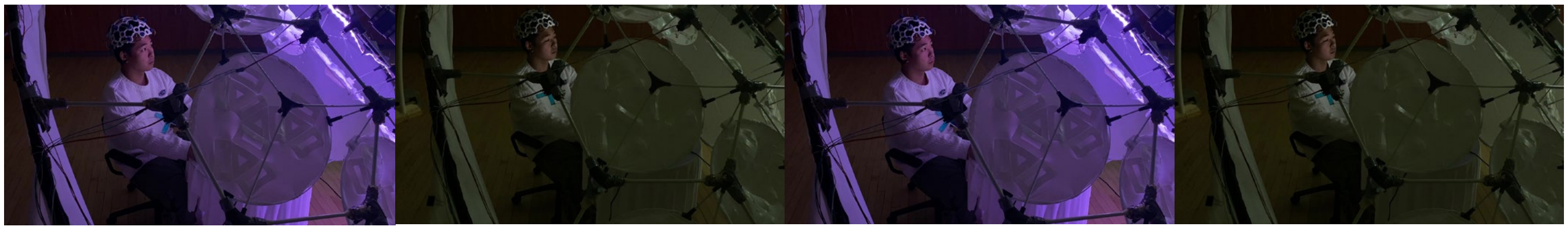

14a

posture when seated at a desk chair, and their typical field of view when working (Figure 10). The structure that we developed consisted of a primary load-bearing arch, flanked by two curved sides that partially surround the user. These supporting elements were built of polyvinyl chloride (PVC) pipe (Schedule 40 tubing, 1.5 inches in diameter) and fiberglass bundles. The Grasshopper plugin “Kangaroo 3D” was used to simulate the behavior of the fiberglass rods, and assist in finalizing the design. Using this software, we first set up a circle with a length of 42 ft. And fixed the left and right symmetry points on the ground. We then connected three-quarters of the circle with constraints, and obtained the ideal form in terms of the materials’ length, width, and height.

Finite element analysis was used to evaluate the structural stability of different form possibilities. We examined three options: Structure 1 had a PVC arch, bending fiberglass rods at the front and back, and a steel strain connected to two sides of the PVC arch; Structure 2 had a PVC arch with bending fiberglass rods at the front; and Structure 3 had a PVC arch with bending fiberglass rods at the front and back (Figure 11). The goal was to identify the option with the least deflection. Using the Grasshopper plugin “Millipede” and an evolutionary algorithm, we determined the sturdiest option to be Structure 3, with a radius of 14.3 mm for the fiberglass rod bundle and a radius of 50.8 mm for the PVC arch.

To achieve the desired angle for pipe bending during assembly, we created a fixed shaping panel and applied heat using a heat gun to raise the temperature of PVC pipe segments. Subsequently, we utilized 3D-printed connectors to join the shaped pipe with the fiberglass bundles (refer to Figure 12). The shape-changing fabric assemblies were then attached to this frame using a Sailrite® Ultrafeed® LSZ Walking Foot sewing machine.

### Biofeedback Design

The EEG approach that is used in the Emotive Room project may be considered a rudimentary type of brain–computer interface, in which the user’s neural activity shapes software responses. In this case, the software responds to the user's emotional states and enacts predetermined responses through changes in architectural shape and color.

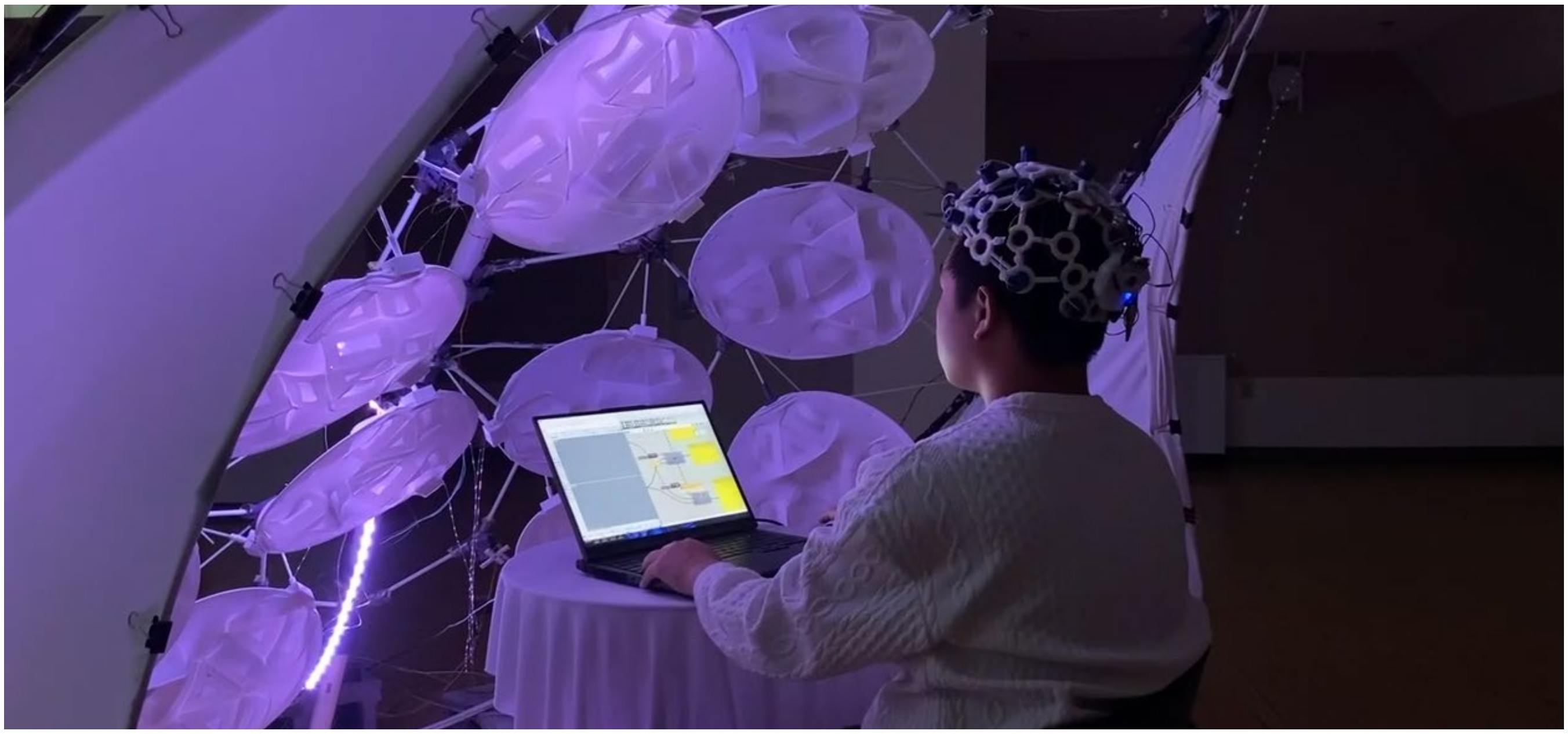

14b

11 Finite element analysis.

12 Fabrication.

13 Biofeedback system construction.

14 In the experiment, the participant is experiencing the effect of the installation and the interactive effect of the light. (a) interactive process. (2) overview.

For the prototype design of the Emotive Room, we defined two broad emotional conditions, “high-stress” (Mode A1) and “low-stress” (Mode An). These conditions are defined from the user’s EEG data, which is collected through a 16-channel OpenBCI headset. The Neuron plug-in for Grasshopper (Xu and Kalantari 2023) is used to evaluate the user’s stress level in real time based on their EEG data. When the system detects a high-stress state, it gradually changes to cool colors and low-frequency shape changes to encourage the user to calm down. Once “Mode An” is achieved based on the EEG data, the system begins to cycle through warmer colors and higher-frequency shape changes to help raise the user’s energy level. The Arduino IDE software platform was used to translate the identified stress states into shape and lighting changes (Figure 13).

## CONCLUSION

This paper has presented the development of an architectural biofeedback mechanism for modulating emotional states in work environments. The project makes several important contributions to the field of computational design. First, it advances the use of brain-computer interface (BCI) in architecture. The use of neural feedback mechanisms for adaptive/responsive architecture is an exciting new direction in the field, and one that merits greater attention. By integrating BCI and biofeedback technology into architectural design, we have the potential to greatly enhance the range and impact of human–building interactions. This direction of research will ultimately lead to greater expressions of human potential and more creative ways for users to engage with the built environment.

Second, the project demonstrates the fabrication of what might be called “surface robots”-- material surfaces that are programmable for active responses. Such active materials are playing an increasing role in “smart” architectural design, with applications ranging from interactive art installations to ordinary home utilities.

In the near future, we plan to test the Emotive Room environment to empirically evaluate its effects on the user's emotional states, and refine the project based on the resulting data (Figure 14). We are also interested in expanding the response range and broadening the contextual application to a wider range of users. Specifically, we aim to accomplish the following goals during the next several years:

1. Integrate additional modes of sensory feedback, in addition to the lighting changes and shape changes. This

will likely include leveraging the power of music to facilitate emotional regulation, as well as the use of playful visual interactions.

2. Evaluate the usefulness of the Emotive Room in additional stress-inducing scenarios, such medical rehabilitation, student learning, and vehicle driving.

3. Use the Emotive Room platform as a means of advancing knowledge about effective environmental stress reduction in various scenarios, for example, by comparing the impacts of color stimulation, rhythmic environmental changes, music, and/or various combinations of such stimuli.

4. Examine the use of Emotive Room stimuli in virtual environments, for the purposes of creating stress-reduction interventions and improving mental health.

## ACKNOWLEDGEMENTS

We extend our deepest gratitude to Jenny Sabin for her invaluable guidance in Design + Tech research, which has been pivotal to the success of this project. Her encouragement has been a tremendous inspiration to us.

We would also like to thank Saleh Kalantari for his important contributions as a minor member of the project, providing valuable advice and mentorship throughout.

Additionally, we acknowledge the support of the M.S. Matter Design Computation program at Cornell University's Department of Architecture, along with the Sabin Lab, and the Design and Augmented Intelligence Lab. Special thanks to Yehong Mi for their dedicated efforts and unwavering encouragement during the project's construction.

We would also like to extend our heartfelt appreciation to the entire staff of the woodshop for their invaluable support in the fabrication process. Without their help, this project would have remained just a digital model on a computer screen.

## IMAGE CREDITS

Figure 1, 2, 5,14: © Thanut Sakdanaraseth
All other drawings and images by the authors.

**Shuo Feng** received their M.Arch from the Southern California Institute of Architecture and is a recent graduate with an M.S. in the Matter Design Computation program at Cornell University.

**Saleh Kalantari** is an assistant professor in Cornell University's Department of Design and Environmental Analysis. He is the director of the Design and Augmented Intelligence Lab (DAIL) at Cornell, where his research group investigates human–technology partnerships in the design process, and the resulting opportunities for innovation and creativity.

**Jenny Sabin** is an architectural designer whose work is at the forefront of a new direction for 21st century architectural practice — one that investigates the intersections of architecture and science. She applies insights and theories from biology and mathematics to the design of responsive material structures and ecological spatial interventions for diverse audiences. Sabin is the Arthur L. and Isabel B. Wiesenberger Professor in Architecture, and the inaugural Chair for the new multicollege Department of Design Tech at the Cornell College of Architecture, Art, and Planning. At Cornell, Sabin has established a new advanced research degree in Matter Design Computation. She is principal of Jenny Sabin Studio, an experimental architectural design studio based Ithaca, New York (NY), and Director of the the Sabin Design Lab at Cornell AAP. Her book, LabStudio: Design Research Between Architecture and Biology, co-authored with Jones was published in July 2017. In that same year, Sabin won MoMA & MoMA PS1's Young Architects Program with her submission, Lumen.